\documentclass[11pt,letterpaper]{article}
\usepackage[T1]{fontenc}
\usepackage{lmodern}
\usepackage{mathtools,amssymb,amsthm}
\usepackage[margin=1in]{geometry}
\usepackage{microtype}
\usepackage[numbers,sort&compress]{natbib}
\usepackage[hidelinks]{hyperref}
\hypersetup{
  pdftitle={A tight lower bound on exact quantum query complexity for symmetric Boolean functions},
  pdfauthor={Zekun Ye, Yunqi Huang, Lvzhou Li, Shenggen Zheng}
}

\newtheorem{theorem}{Theorem}[section]
\newtheorem{question}{Question}
\newtheorem{corollary}[theorem]{Corollary}
\newtheorem{lemma}[theorem]{Lemma}
\theoremstyle{definition}
\newtheorem{definition}[theorem]{Definition}
\newcommand{\QE}{Q_{\mathrm{E}}}
\DeclareMathOperator{\sosdeg}{sosdeg}
\newcommand{\floor}[1]{\lfloor #1\rfloor}
\newcommand{\ceil}[1]{\lceil #1\rceil}
\newcommand{\R}{\mathbb{R}}

\title{A tight lower bound on exact quantum query complexity\\
       for symmetric Boolean functions}
\author{%
  Zekun Ye\thanks{College of Computer and Data Science, Fuzhou University, Fuzhou, China. Email: \href{mailto:yezekun@fzu.edu.cn}{\texttt{yezekun@fzu.edu.cn}}.}
  \and
  Yunqi Huang\thanks{Quantum Science Center of Guangdong-Hong Kong-Macao Greater Bay Area, Shenzhen, China; College of Physics and Optoelectronic Engineering, Shenzhen University, Shenzhen, China. Email: \href{mailto:huangyunqi29@gmail.com}{\texttt{huangyunqi29@gmail.com}}.}
  \and
  Lvzhou Li\thanks{Institute of Quantum Computing and Software, School of Computer Science and Engineering, Sun Yat-sen University, Guangzhou 510006, China. Email: \href{mailto:lilvzh@mail.sysu.edu.cn}{\texttt{lilvzh@mail.sysu.edu.cn}}.}
  \and
  Shenggen Zheng\thanks{Quantum Science Center of Guangdong-Hong Kong-Macao Greater Bay Area, Shenzhen, China. Email: \href{mailto:zhengshenggen@quantumsc.cn}{\texttt{zhengshenggen@quantumsc.cn}}.}
}
\date{}

\begin{document}
\maketitle

\begin{abstract}
A fundamental problem in the query model is to determine the largest separation between deterministic query complexity $D(f)$ and exact quantum query complexity $\QE(f)$. We resolve this problem for symmetric total Boolean functions on $n$ bits by proving that every nonconstant function $f$ in this class satisfies $\QE(f)\ge\ceil{n/2}$, which is tight for the parity function. Since $D(f)=n$ for every such function, we obtain $D(f)\le 2\QE(f)$, showing that exact quantum algorithms achieve at most a twofold speedup on this class and answering an open question of Ambainis, Iraids, and Nagaj (\hyperlink{cite.AIN}{SOFSEM 2017}). 

Our proof uses Blekherman's decomposition into sums of squares to establish a tight lower bound for symmetric partial Boolean functions more generally: every such nonconstant function $f$ defined on inputs of $N$ Hamming weights satisfies $\QE(f)\ge\floor{N/2}$. 
Moreover, when $N=2T+1$ for an integer $T\ge 1$ and $f(x)=1$ for a single Hamming weight, we show that $\QE(f)=T$ if and only if $f$ is a generalized Deutsch--Jozsa function.

\end{abstract}

\section{Introduction}\label{sec:intro}

In the query model, an algorithm computes a Boolean function $f$ by querying bits of the input $x$. The \emph{deterministic query complexity} $D(f)$ is the minimum number of queries made by a deterministic algorithm to compute $f$ in the worst case. Analogously, the \emph{exact quantum query complexity} $\QE(f)$ is the minimum number of queries made by an exact quantum algorithm to compute $f$ in the worst case, where an exact algorithm must output $f(x)$ with probability one for every $x$ in the domain of $f$~\cite{BBCMW,BdW}.

In the study of quantum advantage, a fundamental problem is to determine the largest separation between $D(f)$ and $\QE(f)$. A widely studied setting for this problem is the class of symmetric Boolean functions, whose values depend only on the Hamming weight of the input. This class includes basic functions such as the parity function and threshold functions. For symmetric partial Boolean functions, which are defined on a subset of $\{0,1\}^n$, exact quantum algorithms can achieve exponential speedups over deterministic algorithms, as demonstrated by the Deutsch--Jozsa algorithm~\cite{DJ,CEMM}. This raises the question of how much quantum advantage remains possible for symmetric total Boolean functions, which are defined on the entire Boolean cube. 

Every nonconstant symmetric total Boolean function $f$ on $n$ bits satisfies $D(f)=n$, so determining the largest exact quantum speedup on this class amounts to finding the smallest possible value of $\QE(f)$. Because a single quantum query determines the parity of two bits, the exact quantum query complexity of the $n$-bit parity function is $\ceil{n/2}$~\cite{BBCMW,FGGS}, achieving a separation of a factor of two when $n$ is even. Ambainis, Iraids, and Smotrovs~\cite{AIS} showed that for even $n$, the exact quantum query complexity of the $n$-bit total Boolean function that accepts only inputs of Hamming weight $n/2$ is also $n/2$, and observed that no larger separation was known among symmetric total Boolean functions. Subsequent work determined $\QE(f)$ for several other families of symmetric total Boolean functions~\cite{AIN,CMOdW,YY}, yet no nonconstant function in this class was found to satisfy $\QE(f)<\ceil{n/2}$.

In the nonadaptive model, where all queries are made in parallel, Montanaro~\cite{Mon10} proved that any exact quantum algorithm for a total Boolean function depending on all $n$ input bits makes at least $\ceil{n/2}$ queries. Since every nonconstant symmetric total Boolean function on $n$ bits depends on all $n$ bits, nonadaptive exact quantum algorithms require at least $\ceil{n/2}$ queries for every such function. Allowing quantum operations between successive queries leads to the following question, posed by Ambainis, Iraids, and Nagaj~\cite{AIN}.

\begin{question}\label{q:factor-two}
Does every nonconstant symmetric total Boolean function $f\colon\{0,1\}^n\to\{0,1\}$ satisfy $D(f)\le 2\QE(f)$?
\end{question}

\subsection{Prior approaches}\label{sec:prior}

For a nonconstant symmetric total Boolean function $f$ on $n$ bits, $D(f)=n$ and $\QE(f)$ is an integer, so an affirmative answer to Question~\ref{q:factor-two} amounts to proving $\QE(f)\ge\ceil{n/2}$. The polynomial method yielded the first general lower bounds toward this target. Beals et al.~\cite{BBCMW} showed that the acceptance and rejection probabilities of a $T$-query quantum algorithm are real polynomials in the input bits of degree at most $2T$. Counting roots of the symmetrized acceptance or rejection probability then implies $\QE(f)\ge(n+1)/4$ for every nonconstant symmetric total Boolean function. Moreover, because an exact algorithm accepts with probability $f(x)$ on every input $x\in\{0,1\}^n$, we have $\QE(f)\ge\deg(f)/2$, where $\deg(f)$ is the degree of the unique real multilinear polynomial representing $f$ on the Boolean cube. Combining this inequality with the degree lower bound of von zur Gathen and Roche~\cite{GR}, Beals et al.~\cite{BBCMW} obtained $\QE(f)\ge n/2$ when $n+1$ is prime. For general $n$, their argument gives $\QE(f)\ge n/2-O(n^{0.548})$, and substituting the prime-gap estimate of Baker, Harman, and Pintz~\cite{BHP} improves this to $\QE(f)\ge n/2-O(n^{0.525})$. Most recently, the degree lower bound of Sun and Wang~\cite{SW} yields $\QE(f)\ge n/2-O(n^{1/3}(\log n)^{2/3})$.

Closing the remaining gap requires going beyond the bound $\QE(f)\ge\deg(f)/2$, which can fall strictly below $\ceil{n/2}$. For $n=3$, the symmetric total Boolean function $g$ accepting only inputs of Hamming weight $1$ or $2$ has representing polynomial
\[
    g(x)=x_1+x_2+x_3-x_1x_2-x_1x_3-x_2x_3.
\]
Thus $\deg(g)/2=1$, whereas $\QE(g)=2$~\cite{MJM}.

Stronger lower bounds follow from representing output probabilities as sums of squares. Blekherman's decomposition writes each symmetrized output probability as a weighted sum of univariate squares~\cite{LPdWY,AIN}. Ambainis, Iraids, and Nagaj~\cite{AIN} used this decomposition to prove lower bounds for total functions accepting inputs of two specified Hamming weights, and asked whether the same method could resolve Question~\ref{q:factor-two}.

\subsection{Our results}\label{sec:results}

We answer Question~\ref{q:factor-two} affirmatively by proving a general lower bound for symmetric partial Boolean functions in terms of the number of Hamming layers in their domain. For $n\ge1$ and $x=(x_1,\ldots,x_n)\in\{0,1\}^n$, let $|x|\coloneqq\sum_{i=1}^n x_i$ denote the Hamming weight of $x$. For each $k\in\{0,\ldots,n\}$, the \emph{Hamming layer} of weight $k$ is the set of all $x\in\{0,1\}^n$ with $|x|=k$. Given a nonempty subset $S\subseteq\{0,\ldots,n\}$, define the promise domain
\[
    D_S\coloneqq\{x\in\{0,1\}^n: |x|\in S\},
\]
which is the union of the Hamming layers with weights in $S$. A partial Boolean function $f\colon D_S\to\{0,1\}$ is \emph{symmetric} if $f(x)=f(y)$ for all $x,y\in D_S$ with $|x|=|y|$. For such a function and each $k\in S$, we write $f(k)$ for the value of $f$ on the Hamming layer of weight $k$, and call this layer an \emph{accepting layer} if $f(k)=1$ and a \emph{rejecting layer} if $f(k)=0$.

\begin{theorem}\label{thm:layers}
For $n\ge1$ and a nonempty set $S\subseteq\{0,\ldots,n\}$, let $f\colon D_S\to\{0,1\}$ be nonconstant and symmetric, and let $N\coloneqq|S|$. Then $\QE(f)\ge\floor{N/2}$.
\end{theorem}

\begin{corollary}\label{cor:total}
Every nonconstant symmetric total Boolean function $f$ on $n$ bits satisfies ${\QE(f)\ge\ceil{n/2}}$.
\end{corollary}

Taking $S=\{0,\ldots,n\}$ in Theorem~\ref{thm:layers} yields Corollary~\ref{cor:total} and resolves Question~\ref{q:factor-two} affirmatively, since every nonconstant symmetric total Boolean function on $n$ bits satisfies $D(f)=n\le 2\QE(f)$. Both lower bounds are tight. The exact quantum query complexity of the $n$-bit parity function, which outputs $|x|\bmod 2$, is $\ceil{n/2}$~\cite{BBCMW,FGGS}, matching Corollary~\ref{cor:total} for every $n\ge1$. Consequently, the maximum ratio $D(f)/\QE(f)$ over all nonconstant symmetric total Boolean functions on $n$ bits is $n/\ceil{n/2}$. Likewise, for every $N\ge2$, the parity function on $N-1$ bits is defined on $N$ Hamming layers and its exact quantum query complexity is
\[
    \ceil{(N-1)/2}=\floor{N/2},
\]
matching Theorem~\ref{thm:layers}.

By Theorem~\ref{thm:layers}, any nonconstant symmetric partial Boolean function with $\QE(f)\le T$ is defined on at most $2T+1$ Hamming layers. For $T\ge1$, our next result characterizes the functions on $2T+1$ layers with a single accepting layer that satisfy $\QE(f)=T$.

\begin{theorem}\label{thm:unique}
Let $n$ and $T$ be positive integers, let $S\subseteq\{0,\ldots,n\}$ have $2T+1$ elements, and let $f\colon D_S\to\{0,1\}$ be symmetric with a single accepting layer. Then $\QE(f)=T$ if and only if $n$ is even and $f$ is the generalized Deutsch--Jozsa function
\begin{equation}\label{eq:dj}
  f(x)=\begin{cases}
    1 & \text{if } |x|=n/2,\\
    0 & \text{if } |x|\in\{0,\ldots,T-1\}\cup\{n-T+1,\ldots,n\}.
  \end{cases}
\end{equation}
\end{theorem}

For even $n$ and $T=1$, the function in~\eqref{eq:dj} is the Deutsch--Jozsa problem~\cite{DJ}, which can be solved with one query~\cite{CEMM}, and the $T=1$ case of Theorem~\ref{thm:unique} was established by Qiu and Zheng~\cite{QZ20}. More generally, for even $n$ and $1\le T\le n/2$, Qiu and Zheng~\cite{QZ18} introduced~\eqref{eq:dj} as the generalized Deutsch--Jozsa problem and showed that its exact quantum query complexity is $T$. Theorem~\ref{thm:unique} establishes the converse for all $T\ge1$, showing that no other symmetric function on $2T+1$ promised layers with a single accepting layer satisfies $\QE(f)=T$.

In independent and concurrent work on estimating exact quantum query complexity, Xu, Xue, Zhang, and Wu~\cite{XXZW} also proved Theorem~\ref{thm:layers} and Corollary~\ref{cor:total}. They apply Blekherman's decomposition to a single polynomial, combining restrictions of $f$ with a divided-difference argument, whereas we decompose two sum-of-squares polynomials representing $f$ and $1-f$ and truncate one using the zeros of the other, yielding a simpler proof via Rolle's theorem.

\section{Preliminaries}\label{sec:prelim}

We use the bit oracle
\[
    O_x\lvert i,b,y\rangle=\lvert i,b\oplus x_i,y\rangle,
\]
where $i\in\{0,\ldots,n\}$ is the query index with $x_0=0$, $b\in\{0,1\}$ is the answer bit, $\oplus$ denotes addition modulo two, and $y$ indexes a finite orthonormal basis of the workspace. By deferring intermediate measurements and padding shorter branches with queries to $x_0$, a $T$-query quantum algorithm starts in an input-independent state, alternates $T$ oracle calls with input-independent unitary operations, and measures a designated output qubit. An exact algorithm outputs $f(x)$ with probability one for every $x\in D_S$. After $T$ queries, each final amplitude agrees on $\{0,1\}^n$ with a complex multilinear polynomial of total degree at most $T$~\cite{BBCMW}, and the probability of each output is the sum of the squared real and imaginary parts of its amplitudes.

\begin{definition}\label{def:sos}
For $g\colon D_S\to\R_{\ge 0}$, its \emph{sum-of-squares degree} $\sosdeg_{D_S}(g)$ is the smallest integer $d\ge 0$ for which there exist real polynomials $p_1,\ldots,p_m$ in $x_1,\ldots,x_n$, each of total degree at most $d$, such that
\[
    g(x)=\sum_{\ell=1}^m p_\ell(x)^2\qquad\text{for all } x\in D_S.
\]
We write $\sosdeg(g)$ when the domain is $\{0,1\}^n$.
\end{definition}

Each $p_\ell$ can be multilinearized using $x_i^2=x_i$ on $\{0,1\}^n$. For an exact algorithm, the acceptance and rejection probabilities represent $f$ and $1-f$ on $D_S$, so the amplitude degree bound implies
\begin{equation}\label{eq:query-sos}
    \QE(f)\ge\max\bigl\{\sosdeg_{D_S}(f),\sosdeg_{D_S}(1-f)\bigr\}.
\end{equation}

To exploit symmetry in these representations, we use Blekherman's decomposition into univariate sums of squares. Its weight polynomials are indexed by integers $j$ with $0\le j\le\floor{n/2}$ and are given by
\begin{equation}\label{eq:weights}
  w_j(z)\coloneqq\begin{cases}
    1 & \text{if } j=0,\\
    \prod_{i=0}^{j-1}(z-i)(n-z-i) & \text{if } 1\le j\le\floor{n/2}.
  \end{cases}
\end{equation}
The degree of $w_j$ is $2j$. For an integer weight $k\in\{0,\ldots,n\}$, we have $w_j(k)>0$ if $j\le k\le n-j$, and $w_j(k)=0$ otherwise. We use the following form of Blekherman's theorem~\cite{LPdWY}.

\begin{theorem}[Blekherman]\label{thm:blek}
Let $T$ be an integer with $0\le T\le\floor{n/2}$. If $g\colon\{0,1\}^n\to\R_{\ge 0}$ is symmetric and $\sosdeg(g)\le T$, there exist univariate polynomials $C_0,\ldots,C_T$ such that
\[
    g(x)=\sum_{j=0}^T w_j(|x|)C_j(|x|)
    \qquad\text{for all } x\in\{0,1\}^n,
\]
where each $C_j$ is a sum of squares of real polynomials of degree at most $T-j$.
\end{theorem}

When $f$ and $1-f$ are represented as sums of squares on a promise, we apply the decomposition to their separate extensions to $\{0,1\}^n$.

\begin{lemma}\label{lem:pair}
Let $f\colon D_S\to\{0,1\}$ be symmetric, and let $T$ be an integer with $0\le T\le\floor{n/2}$. Suppose that $\sosdeg_{D_S}(f)\le T$ and $\sosdeg_{D_S}(1-f)\le T$. Then there exist polynomials
\begin{equation}\label{eq:pair}
    P(z)=\sum_{j=0}^T w_j(z)A_j(z),\qquad
    R(z)=\sum_{j=0}^T w_j(z)B_j(z),
\end{equation}
where each $A_j$ and $B_j$ is a sum of squares of real polynomials of degree at most $T-j$, such that
\[
    P(k)=f(k),\qquad R(k)=1-f(k)\qquad\text{for all } k\in S.
\]
If $|S|>2T$, then $P+R\equiv1$.
\end{lemma}

\begin{proof}
Evaluate the representations of $f$ and $1-f$ as sums of squares on $\{0,1\}^n$ and average each over all coordinate permutations. Each average defines a nonnegative symmetric function on $\{0,1\}^n$ of sum-of-squares degree at most $T$ that preserves the values on $D_S$. Applying Theorem~\ref{thm:blek} to both averages yields~\eqref{eq:pair}, where each term has degree at most $2j+2(T-j)=2T$. Since $P+R-1$ vanishes on $S$, it is identically zero when $|S|>2T$.
\end{proof}

\section{Lower bounds via sum-of-squares degree}\label{sec:lower}

For each integer $j$ with $0\le j\le\floor{n/2}$, let
\[
  E_j\coloneqq\begin{cases}
    \emptyset & \text{if } j=0,\\
    \{0,\ldots,j-1\}\cup\{n-j+1,\ldots,n\} & \text{if } 1\le j\le\floor{n/2},
  \end{cases}
\]
be the set of the $j$ smallest and $j$ largest weights in $\{0,\ldots,n\}$, which are the $2j$ roots of $w_j$. Each promised weight belongs to one of the two sets in the next lemma, and counting all their elements also characterizes the case of equality.

\begin{lemma}\label{lem:weights}
Let $T$ be an integer with $0\le T\le\floor{n/2}$, and let $P$ and $R$ be as in~\eqref{eq:pair}, with each $A_j$ and $B_j$ a sum of squares of real polynomials of degree at most $T-j$, such that $P+R\equiv1$. Set
\[
    Z_b\coloneqq\{k\in\{0,\ldots,n\}:P(k)=b\},\qquad b\in\{0,1\}.
\]
If $Z_0$ and $Z_1$ are nonempty, then $|Z_0|+|Z_1|\le2T+1$. Moreover, if $|Z_0|+|Z_1|=2T+1$ and $|Z_0|\ge|Z_1|$, then $E_{u-T}\subseteq Z_0$, where $u\coloneqq|Z_0|$.
\end{lemma}

\begin{proof}
If $|Z_0|<|Z_1|$, exchange $P$ and $R$, which swaps $Z_0$ and $Z_1$ since $P+R\equiv1$. Set $u\coloneqq|Z_0|$ and $v\coloneqq|Z_1|$, so that $u\ge v$. Since $Z_0$ and $Z_1$ are nonempty, $P$ is nonconstant of degree at most $2T$, which implies $T\ge1$ and $u\le2T$. It suffices to consider $u+v\ge2T+1$, which forces $u>T$. Setting $d\coloneqq u-T$ gives $1\le d\le T$.

For $0\le j<d$, since $|E_j|=2j$, we have
\[
    |Z_0\setminus E_j|\ge u-2j=(T-j)+(d-j)\ge T-j+1.
\]
At every $k\in Z_0\setminus E_j$, we have $P(k)=0$, while every term $w_i(k)A_i(k)$ is nonnegative and $w_j(k)>0$. Hence $A_j(k)=0$. Because each polynomial squared in $A_j$ has degree at most $T-j$ and vanishes on $Z_0\setminus E_j$, we obtain $A_j\equiv0$ for all $0\le j<d$. Thus
\[
    P(z)=\sum_{j=d}^T w_j(z)A_j(z).
\]
Since $E_d\subseteq E_j$ for all $j\ge d$, every term in this sum vanishes on $E_d$, and hence $E_d\subseteq Z_0$.

Lee et al.~\cite{LPdWY} observed that truncating Blekherman's decomposition to lower-index terms preserves its values on the outer weights while yielding repeated roots at interior zeros. Adapting this idea, we truncate the decomposition of $R$ in~\eqref{eq:pair} at the index $d$ determined by $Z_0$ and set
\[
    G(z)\coloneqq\sum_{j=0}^{d-1}w_j(z)B_j(z).
\]
Indeed, on $E_d$ the omitted terms vanish, so $G=R=1$. At any $a\in Z_1$, we have $a\notin E_d$ and $R(a)=0$. Since $a\in\{0,\ldots,n\}$ is an integer, all terms $w_j(a)B_j(a)$ of $R(a)$ are nonnegative, and $w_j(a)>0$ for $j<d$. Thus each polynomial squared in $B_j$ for $j<d$ vanishes at $a$, so $(z-a)^2$ divides $G(z)$.

Write $Z_1=\{a_1,\ldots,a_v\}$ with $a_1<\cdots<a_v$. Since $Z_1\cap E_d=\emptyset$ and $n\ge2T\ge2d$, we have
\[
    d-1 < d \le a_1 < \cdots < a_v \le n-d < n-d+1.
\]
By Rolle's theorem, since $G=1$ on $E_d$, $G'$ has a root in $(i,i+1)$ for each $0\le i\le d-2$ and each $n-d+1\le i\le n-1$, producing $2(d-1)$ distinct roots strictly below $d-1$ or above $n-d+1$. Moreover, $G'$ vanishes at each $a_i$ and, again by Rolle's theorem, at least once in $(a_i,a_{i+1})$ for each $1\le i\le v-1$. These four sets of roots are pairwise disjoint, and the counts remain valid when $d=1$ or $v=1$. Since $G$ takes both values $0$ and $1$, $G'$ is nonzero. Hence
\[
    2(d-1)+v+(v-1)\le\deg G'\le2T-1.
\]
It follows that $v\le T+1-d$ and $u+v\le2T+1$. When $|Z_0|+|Z_1|=2T+1$ and $|Z_0|\ge|Z_1|$ initially, no exchange took place, so
\[
    E_{u-T}=E_d\subseteq Z_0.\qedhere
\]
\end{proof}

\begin{theorem}\label{thm:sos}
Every nonconstant symmetric partial Boolean function $f\colon D_S\to\{0,1\}$ satisfies
\[
    \max\bigl\{\sosdeg_{D_S}(f),\sosdeg_{D_S}(1-f)\bigr\}
    \ge\floor{|S|/2}.
\]
\end{theorem}

\begin{proof}
Let $T$ be the larger of the two sum-of-squares degrees. If $|S|\le2T$, the bound holds. Otherwise $n\ge |S|-1\ge2T$, so Lemma~\ref{lem:pair} provides polynomials $P$ and $R$ with $P+R\equiv1$. Each $k\in S$ lies in $Z_{f(k)}$, and $f$ takes both values $0$ and $1$ on $S$, so $Z_0$ and $Z_1$ are nonempty. Lemma~\ref{lem:weights} therefore gives
\[
    |S|\le |Z_0|+|Z_1|\le 2T+1,
\]
and hence $\floor{|S|/2}\le T$.
\end{proof}

\begin{proof}[Proof of Theorem~\ref{thm:layers} and Corollary~\ref{cor:total}]
Combining~\eqref{eq:query-sos} with Theorem~\ref{thm:sos} yields $\QE(f)\ge\floor{N/2}$. For a total function on $n$ bits, $N=n+1$, so the bound becomes
\[
    \floor{(n+1)/2}=\ceil{n/2}.\qedhere
\]
\end{proof}

\section{Characterization of the generalized Deutsch--Jozsa functions}\label{sec:equality}

We now prove Theorem~\ref{thm:unique}, which characterizes the symmetric functions on $2T+1$ promised layers with a single accepting layer that satisfy $\QE(f)=T$. In this extremal case, the equality condition in Lemma~\ref{lem:weights} determines the $2T$ outer layers and forces the polynomial $P$ to be symmetric about $n/2$.

\begin{proof}[Proof of Theorem~\ref{thm:unique}]
Let $a\in S$ be the weight of the unique accepting layer. Suppose $\QE(f)=T$. Since $|S|=2T+1$, we have $n\ge2T$. By~\eqref{eq:query-sos} and Lemma~\ref{lem:pair}, there are polynomials $P$ and $R$ as in~\eqref{eq:pair} with $P+R\equiv1$. All $2T+1$ weights in $S$ belong to $Z_0\cup Z_1$, and Lemma~\ref{lem:weights} gives $|Z_0|+|Z_1|\le2T+1$, so
\[
    Z_0=S\setminus\{a\},\qquad Z_1=\{a\},
\]
where $Z_0$ consists of the weights of the $2T$ rejecting layers. Since $|Z_0|=2T$ and $|Z_1|=1$, the equality statement of Lemma~\ref{lem:weights} yields $E_T\subseteq Z_0$, and hence $Z_0=E_T$.

The polynomial $P$ has degree at most $2T$, vanishes on $E_T$, the set of $2T$ distinct roots of $w_T$, and satisfies $P(a)=1$. Since $a\notin E_T$, we have $w_T(a)\neq 0$ and
\[
    P(z)=\frac{w_T(z)}{w_T(a)}.
\]
The identity $w_T(n-z)=w_T(z)$ therefore implies $P(n-a)=P(a)=1$, so $n-a\in Z_1$. As $a$ is the only element of $Z_1$, we obtain $a=n-a$. Thus $n$ is even and $a=n/2$, so $S=E_T\cup\{n/2\}$ and $f$ is given by~\eqref{eq:dj}.

Conversely, suppose $n$ is even and $f\colon D_S\to\{0,1\}$ is given by~\eqref{eq:dj}. Since $S\subseteq\{0,\ldots,n\}$ has $2T+1$ elements, we have $1\le T\le n/2$. For this range of $T$, Qiu and Zheng~\cite{QZ18} showed that the generalized Deutsch--Jozsa function~\eqref{eq:dj} satisfies $\QE(f)=T$.
\end{proof}


\section{Conclusion}\label{sec:conclusion}

We proved that every nonconstant symmetric partial Boolean function defined on $N$ Hamming layers satisfies $\QE(f)\ge\floor{N/2}$, via a matching lower bound on the maximum of the sum-of-squares degrees of $f$ and $1-f$. In particular, every nonconstant symmetric total Boolean function on $n$ bits satisfies $\QE(f)\ge\ceil{n/2}$, answering Question~\ref{q:factor-two} of Ambainis, Iraids, and Nagaj~\cite{AIN}. Consequently, the maximum possible ratio $D(f)/\QE(f)$ over all nonconstant symmetric total Boolean functions on $n$ bits is $n/\ceil{n/2}$, which is achieved, for example, by the $n$-bit parity function. For symmetric partial Boolean functions, our lower bound implies that any nonconstant function computable with $T$ queries is defined on at most $2T+1$ Hamming layers. For functions on $2T+1$ layers with $T\ge1$ and a single accepting layer, we further showed that $\QE(f)=T$ if and only if $f$ is a generalized Deutsch--Jozsa function.

A natural open problem is to characterize all symmetric partial Boolean functions on $2T+1$ Hamming layers that satisfy $\QE(f)=T$, removing the assumption of a single accepting layer in Theorem~\ref{thm:unique}.

\section*{Acknowledgments}
Zekun Ye was supported by start-up research funding from Fuzhou University (Grant No.~XRC-26004). Yunqi Huang and Shenggen Zheng were supported by the Guangdong Provincial Quantum Science Strategic Initiative (Grant No.~GDZX2503001) and the Shenzhen Science and Technology Program (Grant No.~ZDYJ20251211120859002). Lvzhou Li was supported by the National Natural Science Foundation of China (Grant No. 62672527, 62272492),  the Guangdong Provincial Quantum Science Strategic Initiative (Grant No. GDZX2603009, GDZX2303007).


\section*{Declaration of generative AI}
During the preparation of this work, the authors used generative large language models to assist with exploring proof ideas, checking intermediate arguments, conducting literature search, and improving the readability and language of the manuscript. After using these tools, the authors independently verified all proofs, reviewed and edited the content as needed, and take full responsibility for the content of the manuscript.

\bibliographystyle{unsrtnat}
\bibliography{ref}
\end{document}